\documentclass[prx,amsmath,amssymb, notitlepage, twocolumn,
nofootinbib,
superscriptaddress,
longbibliography
]{revtex4-1}

\usepackage{amsmath}
\usepackage{tabularx,graphicx}
\usepackage{epstopdf}
\usepackage{makecell}

\usepackage{graphicx}
\usepackage{latexsym}
\usepackage{amssymb}
\usepackage{amsmath}
\usepackage{color, colortbl}
\usepackage{mathtools}
\usepackage{psfrag}
\usepackage{bbm}
\usepackage{bm}
\usepackage{titlesec}
\usepackage{dsfont}
\usepackage{feynmp}
\usepackage{slashed}
\usepackage{multirow}
\usepackage{xurl}
\usepackage{xr}
\usepackage{xcite}

\newcommand{\beq}{\begin{eqnarray}}
	\newcommand{\eeq}{\end{eqnarray}}

\newcommand{\bsp}{\begin{aligned}}
	\newcommand{\esp}{\end{aligned}}

\makeatletter
\newcommand*{\addFileDependency}[1]{
  \typeout{(#1)}
  \@addtofilelist{#1}
  \IfFileExists{#1}{}{\typeout{No file #1.}}
}
\makeatother

\newcommand*{\myexternaldocument}[1]{
    \externaldocument{#1}
    \addFileDependency{#1.tex}
    \addFileDependency{#1.aux}
}

\myexternaldocument{supplemental}

\usepackage{xcolor}
\definecolor{darkblue}{rgb}{0.,0.,0.4}
\definecolor{darkred}{rgb}{0.5,0.,0.}
\definecolor{BlueViolet}{RGB}{138,43,226}
\definecolor{SkyBlue}{RGB}{30,144,255}
\definecolor{DarkGreen}{RGB}{0,100,0}

\usepackage{xr-hyper}
\usepackage[colorlinks=true,linkcolor=darkblue,citecolor=blue,urlcolor=darkred]{hyperref}
\usepackage[normalem]{ulem}

\usepackage{mathrsfs}

\usepackage{comment}

\usepackage{pst-all}
\usepackage{leftidx}

\usepackage[off]{auto-pst-pdf} 
\usepackage{booktabs}
\usepackage{yfonts}



\myexternaldocument{Supp}

\usepackage[caption=false]{subfig}

\usepackage{enumitem}

\begin{document}

\title{Gauge theoretic approach can predict\\ microscopically forbidden quantum phases of matter}

\author{Kangle Li}
\affiliation{Department of Physics, National University of Singapore, 117551, Singapore}

\author{Liujun Zou}
\affiliation{Department of Physics, National University of Singapore, 117551, Singapore}

\begin{abstract}

The gauge theoretic approach is widely used to predict and classify quantum phases of matter. Via a concrete example, here we show that quantum phases predicted by this approach can actually be microscopically forbidden. This example is a honeycomb lattice system with a qubit at each site, which has $U(1)\times U(1)$ and translation symmetries that rule out a symmetry-enriched $\mathbb{Z}_2$ topological phase, but this phase can be constructed using Schwinger bosons. We demonstrate that this phenomenon is due to the additional degrees of freedom introduced in the gauge theoretic approach. Our work calls for reexaminations of results based on the gauge theoretic approach.

\end{abstract}

\maketitle

{\it Introduction} -- A central goal of the theory of quantum matter is to predict and classify the quantum phases of matter in a given system. This task is rather challenging in strongly correlated systems, which often lack exact solutions. In this case, the gauge theoretic approach is arguably the most widely used approach, with applications ranging from Kondo physics to quantum spin liquids, to quantum Hall systems, to exotic quantum criticality, etc \cite{Abrikosov1965, Barnes1976, Read1983, Coleman1984, Affleck1985, Auerbach1986, Zou1988, Baskaran1988, Read1989a, Zhang1989, Read1989, Jain1989, Read1991, Lee1992, Halperin1993, Wen2002, Senthil2002, Senthil2003, Senthil2003a, Kitaev2005, Wang2006, Lu2010, Yao2010, Lu2011, Savary2011, Chen2011, Dodds2013, Lu2014, Song2014, Yang2015, Huang2016, Zou2018, Zhang2020, Zou2020, Zou2020a, Chern2021, Desrochers2022, Ma2022, Maity2024, An2025, Maity2026, Raj2026, Maity2026a}. In this approach, one maps the original system to a gauge theory, from which an effective field theory and a projected wave function are constructed to describe the original system.

Since the gauge theoretic approach is often not exact and involves a nontrivial map, one should examine whether its associated effective field theory and projected wave function are indeed valid descriptions of the original systems. The conventional belief is ``yes". However, assuming the validity of the effective field theory, recently Ref. \cite{Sarma2026} pointed out that the projected wave function may fail to reproduce the physics of this effective field theory. Here we address a more fundamental issue: Can such an effective field theory also be invalid? In particular, can the effective field theory from a seemingly standard gauge theoretic treatment make some predictions that violate some basic constraints in the original system?

In this work, we show that the effective field theory from the gauge theoretic approach can predict quantum phases that are forbidden by the microscopic constraints of the original system. We will present a concrete example to demonstrate this phenomenon, whose origin is the additional degrees of freedom that are often introduced in the gauge theoretic approach. This work deepens our understanding of the validity of the gauge theoretic approach, and calls for reexaminations of numerous results based on it.

\begin{figure}
    \centering
    \includegraphics[width=0.9\linewidth]{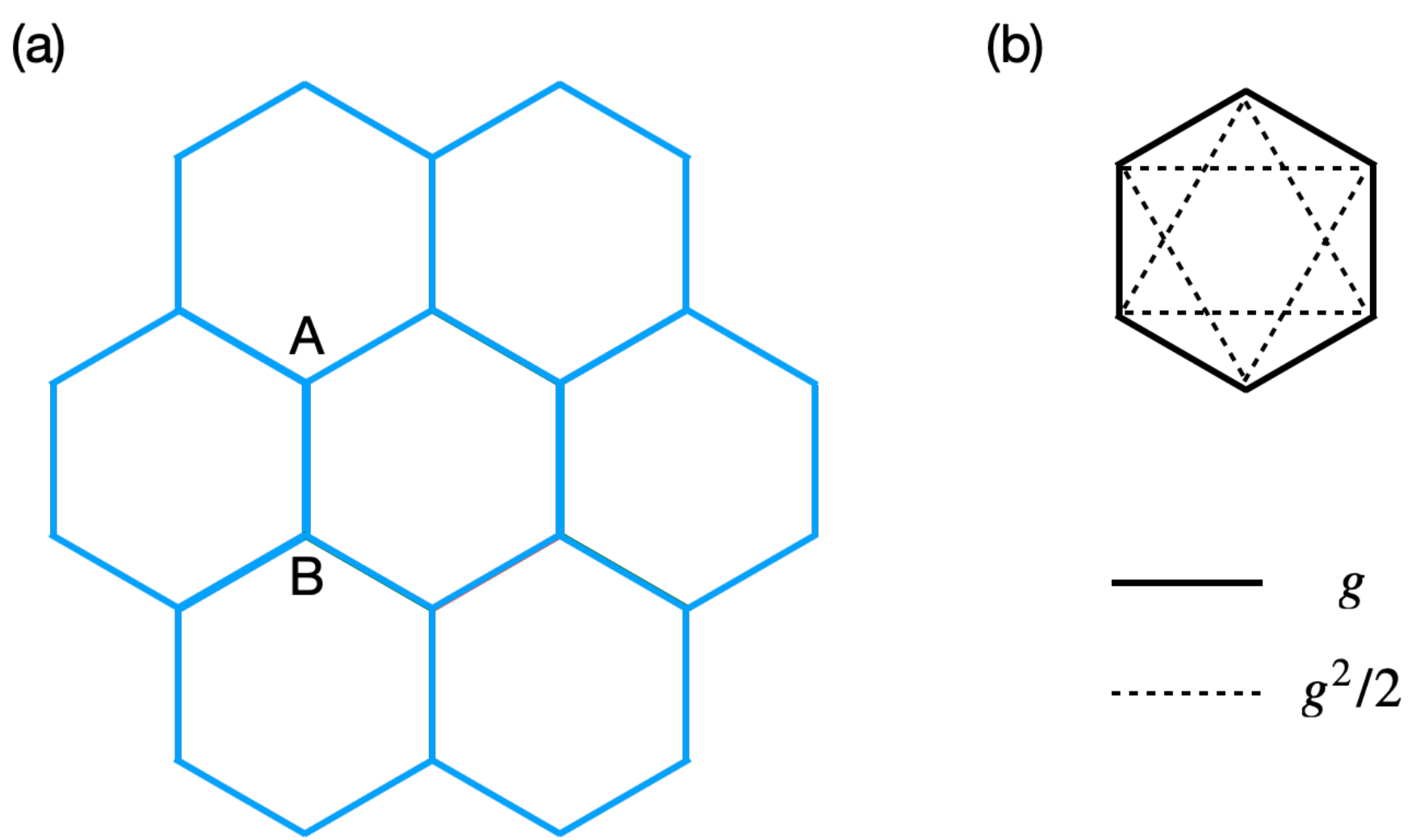}
    \caption{(a) The honeycomb lattice and its $A$ and $B$ sublattices. (b) The nearest-neighbor and next-nearest-neighbor interaction strengths of Eq. \eqref{eq: mean field Hamiltonian} in units of $E_0$.}
    \label{fig: honeycomb}
\end{figure}

{\it Example.} -- Our example lives on a honeycomb lattice, where each site hosts a spin-1/2 moment (see Fig. \ref{fig: honeycomb}). Denote the spin operators at site $i$ by $\vec S_i:=(S_i^x, S_i^y, S_i^z)^T$. We assume that the system has the lattice translation symmetry under which $\vec S_i\rightarrow \vec S_{T(i)}$, where $T(i)$ is obtained by acting translation $T$ to $i$, and a $U(1)_A\times U(1)_B$ symmetry generated by $Q_A=\sum_{i\in A}(S^z_i+\frac{1}{2})$ and $Q_B=\sum_{i\in B}(S^z_i+\frac{1}{2})$, where $i\in A$ and $i\in B$ indicate that $i$ belongs to the $A$ and $B$ sublattices, respectively. Usually a system does not have these two $U(1)$ symmetries separately, but our purpose here is just to present a conceptually clean example where the gauge theoretic approach can violate some microscopic constraint, so we will not concern in which materials such symmetries can arise.

Suppose our goal is to classify the quantum phases of matter in this system, and we use the Schwinger boson approach, which is one of the most standard implementations of the gauge theoretic approach \cite{Read1989, Read1991}. 
Concretely, we write the spin operators as
\beq \label{eq: Schwinger boson}
\vec S_i = b^\dag_i\frac{\vec\sigma}{2}b_i,
\eeq
where $b_i=(b_{i\uparrow}, b_{i\downarrow})^T$ are Schwinger boson operators at site $i$ that satisfy the canonical commutators $[b_{i\sigma}, b_{j\sigma'}]=0$ and $[b_{i\sigma}, b^\dag_{j\sigma'}]=\delta_{ij}\delta_{\sigma\sigma'}$, with $\sigma, \sigma'\in\{\uparrow, \downarrow\}$. Importantly, we impose the constraint 
\beq \label{eq: constraint}
b^\dag_ib_i=1
\eeq 
for all sites $i$, so that Eq. \eqref{eq: Schwinger boson} gives a bijection between the operators in the constrained Hilbert space and those in the original system. In other words, a bosonic system satisfying Eq. \eqref{eq: constraint} is equivalent to our original system.

By the standard recipe of the gauge theoretic approach, the following mean-field Hamiltonian of the Schwinger bosons predicts that certain quantum phase of matter can be realized in the original spin system by tuning the Hamiltonian of the physical spins:
\beq \label{eq: mean field Hamiltonian}
\begin{split}
H_{\rm MF}
=&E_0\sum_ib_i^\dag b_i + i gE_0 \sum_{\langle i, j\rangle}(b_{i\downarrow}b_{j\downarrow}-b_{i\downarrow}^\dag b_{j\downarrow}^\dag)\\
+&\frac{g^2E_0}{2}\sum_{\langle\langle i, j\rangle\rangle}(b_{i\downarrow}+b_{i\downarrow}^\dag)(b_{j\downarrow}+b_{j\downarrow}^\dag).
\end{split}
\eeq
Here $E_0>0$ is an overall energy scale, $g=\sqrt{8/27}$, and $\langle i, j\rangle$ and $\langle\langle i, j\rangle\rangle$ represent nearest-neighbor and next-nearest-neighbor couplings, respectively (see Fig. \ref{fig: honeycomb}). Below we will identify the effective field theory and quantum phase predicted by $H_{\rm MF}$ as a certain symmetry-enriched $\mathbb{Z}_2$ topological phase, and later we will show that this phase cannot be realized in the original system due to some microscopic constraint.

The choice of the mean-field Hamiltonian is not unique. Eq. \eqref{eq: mean field Hamiltonian} is chosen to have the following properties, and any other $H_{\rm MF}$ with these properties also suffices for our purposes:
\begin{enumerate}
    \item Translation symmetries act on $H_{\rm MF}$ as $b_{i}\rightarrow b_{T(i)}$, where $T(i)$ is the site obtained from $i$ by translation $T$.

    \item The $U(1)_A$ symmetry acts as $b_{i\uparrow}\rightarrow e^{i\theta}b_{i\uparrow}, b_{i\downarrow}\rightarrow b_{i\downarrow}$ if $i\in A$ and $b_i\rightarrow b_i$ if $i\in B$, and the $U(1)_B$ symmetry acts as $b_{i\uparrow}\rightarrow e^{i\theta}b_{i\uparrow}, b_{i\downarrow}\rightarrow b_{i\downarrow}$ if $i\in B$ and $b_i\rightarrow b_i$ if $i\in A$.
    
    \item In a system with $N_s$ sites, Eq. \eqref{eq: Schwinger boson} could be compatible with a $U(1)^{\otimes N_s}$ symmetry, under which $b_i\rightarrow e^{i\theta_i}b_i$. But its only subgroup respected by $H_{\rm MF}$ is a $\mathbb{Z}_2$ subgroup, which acts as $b_i\rightarrow -b_i$.
    
    \item $H_{\rm MF}$ is gapped and $\langle b_i^\dag b_i\rangle=1$ for all $i$ in the ground state of $H_{\rm MF}$.

\end{enumerate}

The first three properties may be obvious, and the last property is explained in the Supplemental Material (SM) \cite{supp}. We will follow the recipe of the gauge theoretic approach to use these properties to identify the effective theory and corresponding quantum phase of $H_{\rm MF}$. To this end, note that Property 3 means that the invariant gauge group of $H_{\rm MF}$ is $\mathbb{Z}_2$, and we should regard the Schwinger bosons as being coupled to an emergent dynamical $\mathbb{Z}_2$ gauge field \cite{Wen2002}. Together with Property 4, it suggests that the original system can realize a gapped $\mathbb{Z}_2$ topological phase. In such a phase, there are three types of nontrivial anyons, which are often denoted by $e$, $m$ and $\epsilon$, where $e$ can be viewed as the Schwinger boson, $m$ can be viewed as the bosonic $\pi$-flux of the emergent $\mathbb{Z}_2$ gauge field, and $\epsilon$ can be viewed as the fermionic bound state of $e$ and $m$ \cite{Kitaev1997}.

This $\mathbb{Z}_2$ topological phase has translation and $U(1)_A\times U(1)_B$ symmetries. In general, these symmetries may act on the anyons in a ``fractionalized" way \cite{Essin2012, Barkeshli2014, Li2026}. Specifically, on the $e$ anyon the original translation symmetries along the two Bravais vectors may anti-commute, and $e$ may carry either integer or half charge under either $U(1)_A$ or $U(1)_B$. Because $e$ comes from the Schwinger boson $b_i$, Properties 1 and 2 above imply that in our case translations commute on $e$ and $e$ carry integer charges under both $U(1)_A$ and $U(1)_B$.

Now we argue that a $\mathbb{Z}_2$ topological phase with such a symmetry fractionalization pattern cannot emerge in the original system due to some microscopic constraint. To see it, note that in a $\mathbb{Z}_2$ topological phase with translation and $U(1)$ symmetries (here the $U(1)$ can be either $U(1)_A$ or $U(1)_B$), if translations do not change the anyon types, as is the case here, then one of the anyons can be viewed as a ``background" anyon (denoted by $B$), whose braiding phase factor with anyon $a$ is $1$ ($-1$) if translations commute (anti-commute) on $a$ \cite{Zaletel2014, Cheng2015, Bonderson2016}, and whose $U(1)$ charge $q_B$ is \cite{Bonderson2016, Lu2017}
\beq \label{eq: microscopic constraint}
q_B=\nu\ (\rm mod \ 1),
\eeq
where the filling factor $\nu=Q/N_c$ with $Q$ the charge of the ground state under the $U(1)$ symmetry and $N_c$ the number of unit cells in the system.

From the previous discussion, translations commute on $e$, so $B$ can only be the trivial anyon or $e$ itself, which always carries an integer charge under both $U(1)_A$ and $U(1)_B$. Now Eq. \eqref{eq: microscopic constraint} means that $\nu\in\mathbb{Z}$ for both $U(1)_A$ and $U(1)_B$. By the definitions of the generators of $U(1)_A$ and $U(1)_B$, all states with $\nu\in\mathbb{Z}$ for both $U(1)_A$ and $U(1)_B$ are product states, which cannot carry a $\mathbb{Z}_2$ topological order. Therefore, the $\mathbb{Z}_2$ topological phase predicted by the gauge theoretic approach is microscopically forbidden!

{\it Additional degrees of freedom.} -- Why does the gauge theoretic approach predict a microscopically forbidden quantum phase in the above? The reason is that this approach introduces some additional degrees of freedom that are not present in the original system.

To understand it, the perspective in Refs. \cite{Chen2011} and \cite{Song2014} is particularly helpful. From this perspective, instead of mapping the original system to a gauge theory, it is instructive to start with a lattice gauge theory and examine when it reduces to the original system. Concretely, in our case, we start with a $\mathbb{Z}_2$ lattice gauge theory, and at each site $i$ we have the bosonic matter field $b_i$, while on each link $ij$ connecting sites $i$ and $j$ there is a $\mathbb{Z}_2$ gauge connection $Z_{ij}$ satisfying $Z_{ij}=Z_{ji}$ and $Z_{ij}^2=1$. Moreover, we define the Gauss law satisfied by the physical Hilbert space as:
\beq \label{eq: Gauss law}
(-1)^{b_i^\dag b_i}\prod_{j:j\sim i}X_{ij}=-1,
\eeq
where $j\sim i$ means that $j$ is a nearest-neighbor site of $i$, $X_{ij}$ is the $\mathbb{Z}_2$ version of the electric field which satisfies $X_{ij}Z_{ij}=-Z_{ij}X_{ij}$, and the $-1$ on the right hand side represents some background gauge charge.

We can take the Hamiltonian of the gauge theory as
\beq \label{eq: Hamiltonian of gauge theory}
\begin{split}
H_{\rm LGT}=&E_0\sum_ib_i^\dag b_i + i gE_0 \sum_{\langle i, j\rangle}(b_{i\downarrow}Z_{ij}b_{j\downarrow}-b_{i\downarrow}^\dag Z_{ij} b_{j\downarrow}^\dag)\\
&+\frac{g^2E_0}{2}\sum_{\langle\langle i, j\rangle\rangle}
(b_{i\downarrow}+b_{i\downarrow}^\dag)Z_{ik}Z_{kj}(b_{j\downarrow}+b_{j\downarrow}^\dag)\\
&-K\sum_p\left(\prod_{\langle ij\rangle\in\partial p}Z_{ij}\right)-h\sum_{\langle ij\rangle}X_{ij},
\end{split}
\eeq
where $p$ runs over all hexagonal plaquettes of the lattice, and in the second line the site $k$ is connected to both $i$ and $j$ by a link.

In the limit where $h\rightarrow\infty$, at low energies $X_{ij}\approx 1$, $Z_{ij}\approx 0$, and Eq. \eqref{eq: Gauss law} reduces to $b_i^\dag b_i\in 2\mathbb{Z}+1$. Upon further taking a large $E_0$, this constraint exactly becomes Eq. \eqref{eq: constraint}, which is the equation that defines our original system. Namely, in this limit, the lattice gauge theory reduces to the original system. 

The gauge theoretic approach assumes that all quantum phases that can be realized by changing the parameters in the gauge theory Eq. \eqref{eq: Hamiltonian of gauge theory} can also be realized by some local Hamiltonian of the original system. In particular, we can take $h=0$ and $K>0$ in Eq. \eqref{eq: Hamiltonian of gauge theory}, which is the standard realization of a deconfined $\mathbb{Z}_2$ lattice gauge theory \cite{Kogut1979}. In this case, we may fix a gauge by taking $Z_{ij}=1$ for all links, and then Eq. \eqref{eq: Hamiltonian of gauge theory} reduces to precisely Eq. \eqref{eq: mean field Hamiltonian}. This theory precisely describes the $\mathbb{Z}_2$ topological phase identified before.

So we see that the $\mathbb{Z}_2$ topological phase can be realized if we introduce the additional degrees of freedom on the links, which are absent in the original system. In fact, in certain sense the $\mathbb{Z}_2$ topological order can be completely attributed to these additional degrees of freedom. In SM \cite{supp}, we present a finite-depth quantum circuit $U$ that preserves the Gauss law and the translation and $U(1)_A\times U(1)_B$ symmetries, such that
\beq
\begin{split}
&U^\dag H_{\rm LGT}U\\ = &\frac{E_0}{3}\sum_{i}(b_{i\downarrow}^\dag b_{i\downarrow}+3b_{i\uparrow}^\dag b_{i\uparrow})-K\sum_p\left(\prod_{\langle ij\rangle\in\partial p}Z_{ij}\right)\\
&-\frac{N_sE_0}{3}
\end{split}
\eeq
when $h=0$. In this transformed Hamiltonian, apart from the last constant term, the first term only acts on the matter fields, whose ground state is a product state, and the second term only acts on the gauge fields, which realizes a pure deconfined $\mathbb{Z}_2$ gauge theory related to the topological order.

{\it Discussion.} -- In this work, we have demonstrated that the gauge theoretic approach often used in the literature to predict and classify quantum phases of matter can lead to some false positives, i.e., effective field theories and quantum phases that are forbidden by some microscopic constraints of the original system. These false positives can appear because the gauge theoretic approach often introduces some additional degrees of freedom that are absent in the original system.

In our consideration, it is important to fix the allowed microscopic degrees of freedom before studying which quantum phases are realizable. Various other studies considered the situation where certain additional degrees of freedom are also allowed \cite{Seifnashri2025, bols2025, Tu2025, Czajka2025}. However, in many concrete models and experimental setups, the low-energy microscopic degrees of freedom are already fixed by the energetics of the system, at least approximately. So the physically relevant classification of quantum phases that can be realized in these cases should indeed respect all constraints from the fixed microscopic degrees of freedom.

We emphasize that our results do not imply that all previous gauge theoretic treatments are incorrect. Many of these treatments have numerical and experimental supports \cite{Read1989a, Zhang1989, Jain1989, Halperin1993}, and some of them are even exact \cite{Kitaev2005, Yao2010, Ma2022}. It is helpful to understand what makes the gauge theoretic treatments in Refs. \cite{Kitaev2005, Yao2010, Ma2022} exact. From our perspective, an important feature of the treatments in Refs. \cite{Kitaev2005, Yao2010, Ma2022} is that the gauge connections there can also be expressed using the matter fields, so no additional degree of freedom needs to be introduced and it is possible for these treatments to respect all microscopic constraints. This is in sharp contrast to the example discussed above, where the gauge connections are distinct from the matter fields and they are only related by the Gauss law. In fact, in SM \cite{supp} we argue that as long as the Schwinger bosons have a non-interacting mean field, it is impossible to use matter fields to also exactly represent the gauge connections in a way similar to Refs. \cite{Kitaev2005, Yao2010, Ma2022}.

Is there a simple and unified way to judge whether a non-exact gauge theoretic treatment satisfies all microscopic constraints of the original system? Unfortunately, currently we do not have an answer to this question. A gauge theoretic treatment may be further supported if the mean-field Hamiltonian can be obtained from the original Hamiltonian by self consistently decoupling the interactions. However, in many classification problems, only the microscopic degrees of freedom and symmetries are fixed, while the Hamiltonians can vary, so it is unrealistic to check whether the mean-field Hamiltonian can be obtained in this way. Moreover, even if the mean-field Hamiltonian can be obtained from a specific microscopic Hamiltonian by self-consistent decoupling, this process often involves uncontrolled approximations and cannot be regarded as a rigorous justification of the realizability of some quantum phase in the original system.

To predict and classify quantum phases of matter in a given system, one may also wonder whether approaches other than the gauge theoretic approach can be used as a unified systematic framework. Refs. \cite{Zou2021, Ye2021, Ye2023, Liu2024, Hao2026} applied an anomaly-based framework under a ``hypothesis of emergibility". However, this hypothesis assumes that adding degrees of freedom without changing the anomaly of the system will not change which quantum phases can be realized, while our example disproves this assumption. Again, our results do not mean that all quantum phases predicted in Refs. \cite{Zou2021, Ye2021, Ye2023, Liu2024, Hao2026} are incorrect, but currently we do not have a solid theoretic basis for these predictions. It is useful to see if the hypothesis of emergibility can be modified in a way, so that it can capture all microscopic constraints and be developed into a faithful and systematic framework to predict and classify quantum phases of matter. We leave these to future work.

{\it Acknowledgements} -- We acknowledge the use of ChatGPT 6 Astra, 6.2 Astra and 6.3 Astra for exploring and analyzing the examples, and for proofreading the manuscript. The original idea in this work is due to us, and we have verified all results generated by AI. The entire paper is written by us, and we take the full responsibility for the content of this work. This research is
supported by the National University of Singapore start-up grants A-0009991-00-00 and A0009991-01-00. Any opinions, findings and conclusions or recommendations expressed in this material are those of the authors and do not reflect the views of National University of Singapore or Ministry of Education, Singapore.

\nocite{Chen2011a,COLPA1978327,COLPA1986377,Xu2020,Liu2026,Adesso2014,Griffet2022}
\bibliography{lib.bib}

\end{document}


\title{Supplemental Material for ``Gauge theoretic approach can predict microscopically forbidden quantum phases of matter''}

\author{Kangle Li}
\affiliation{Department of Physics, National University of Singapore, 117551, Singapore}

\author{Liujun Zou}
\affiliation{Department of Physics, National University of Singapore, 117551, Singapore}

\maketitle
\tableofcontents\

In this supplemental material, we discuss the spectrum of the mean-field Hamiltonian of the Schwinger bosons in Sec. \ref{app: mean field}, how the Hamiltonian of the lattice gauge theory can be converted into a ``decoupled" form by a finite-depth quantum circuit in Sec. \ref{app: decoupling}, and why no non-interacting mean field of Schwinger bosons admits an exact gauge theoretic treatment as those of Refs. \cite{Kitaev2005, Yao2010, Ma2022} in Sec. \ref{app: always non-exact}.

\section{More details of the mean-field Hamiltonian} \label{app: mean field}

In the main text, the mean-field Hamiltonian of the Schwinger bosons is taken as
\beq \label{eq: mean field Hamiltonian supp}
H_{\rm MF}
=E_0\sum_ib_i^\dag b_i + i gE_0 \sum_{\langle i, j\rangle}(b_{i\downarrow}b_{j\downarrow}-b_{i\downarrow}^\dag b_{j\downarrow}^\dag)
+\frac{g^2E_0}{2}\sum_{\langle\langle i, j\rangle\rangle}(b_{i\downarrow}+b_{i\downarrow}^\dag)(b_{j\downarrow}+b_{j\downarrow}^\dag).
\eeq
In this section, we use a finite-depth quantum circuit $V$ (see Eq. \eqref{eq: circuit 1}) that preserves the translation, $U(1)_A\times U(1)_B$ and $\mathbb{Z}_2$ symmetries to convert it into a simple form:
\beq \label{eq: mean field simplified}
V^\dag H_{\rm MF}V = H_0 - \frac{N_sE_0}{3},
\eeq
with
\beq \label{eq: atomic insulator}
H_0=\frac{E_0}{3}\sum_i(b_{i\downarrow}^\dag b_{i\downarrow}+3b_{i\uparrow}^\dag b_{i\uparrow})
\eeq
and $N_s$ the number of sites in the system. In the above, the $\mathbb{Z}_2$ symmetry acts as $b_i\rightarrow -b_i$, which gives the invariant gauge group of this mean-field Hamiltonian. Based on this result, we know that $H_{\rm MF}$ is gapped and has a unique ground state. In fact, the existence of the above circuit and the on-site form of $H_0$ imply that $H_{\rm MF}$ is a trivial symmetry-protected topological phase with translation, $U(1)_A\times U(1)_B$ and $\mathbb{Z}_2$ symmetries \cite{Chen2011a}. We will also see that in the ground state $\langle b_i^\dag b_i\rangle=1$ for all sites $i$.

\subsection{$H_{\rm MF}$ as a sum of Hamiltonians of simple harmonic oscillators}

To simplify $H_{\rm MF}$ as Eq. \eqref{eq: mean field simplified}, we first note that $H_{\rm MF}$ can actually be written as a sum of Hamiltonians of simple harmonic oscillators. To see it, introduce
\beq
x_i=\frac{b_{i\downarrow}+b_{i\downarrow}^\dag}{\sqrt{2}},
\quad
p_i=\frac{b_{i\downarrow}-b_{i\downarrow}^\dag}{\sqrt{2}i},
\eeq
which satisfies $[x_i, p_j]=i\delta_{ij}$, $[x_i, x_j]=[p_i, p_j]=0$. Then
\beq \label{eq: perfect square intermediate}
\begin{split}
H_{\rm MF}/E_0
=&\sum_ib_{i\uparrow}^\dag b_{i\uparrow}+\frac{1}{2}\sum_i(x_i^2+p_i^2-1)-g\sum_{\langle i, j\rangle}(p_ix_j + x_ip_j)+g^2\sum_{\langle\langle i,j\rangle\rangle}x_ix_j\\
=&\sum_i\left(b_{i\uparrow}^\dag b_{i\uparrow}-\frac{1}{2}\right)+\frac{1}{2}\sum_i(x_i^2+p_i^2)-g\sum_ip_iY_i+g^2\sum_{\langle\langle i,j\rangle\rangle}x_ix_j,
\end{split}
\eeq
where $Y_i=\sum_{j\sim i}x_j$, with $j\sim i$ indicating that $i$ and $j$ are connected by a link. Noting that
\beq
Y_i^2=x_j^2+x_k^2+x_l^2+2(x_jx_k+x_kx_l+x_lx_j)
\eeq
with the three sites connected to $i$ denoted by $j,k,l$, so Eq. \eqref{eq: perfect square intermediate} can be written as
\beq \label{eq: mean field perfect square}
H_{\rm MF}/E_0=\sum_i\left(b_{i\uparrow}^\dag b_{i\uparrow}-\frac{1}{2}\right)+\frac{1}{2}\sum_i\left[(p_i-gY_i)^2+(1-3g^2)x_i^2\right].
\eeq

Note that $[x_i, p_j-gY_j]=i\delta_{ij}$, $[x_i, x_j]=0$ and $[p_i-gY_i, p_j-gY_j]=-g([p_i, Y_j]+[Y_i, p_j])=0$. So Eq. \eqref{eq: mean field perfect square} is a sum of Hamiltonians of simple harmonic oscillators.

\subsection{Finite-depth quantum circuit}

Now we are ready to find the quantum circuit $V$ in Eq. \eqref{eq: mean field simplified}. We take
\beq \label{eq: gates 1}
S=e^{-\frac{i\ln 3}{4}\sum_i(x_ip_i+p_ix_i)},
\quad
C=e^{ig\sum_{\langle i,j\rangle}x_ix_j},
\eeq
then
\beq \label{eq: circuit 1}
V=CS
\eeq
is a depth-4 quantum circuit that preserves translation, $U(1)_A\times U(1)_B$ and $\mathbb{Z}_2$ symmetries. Below we show that Eq. \eqref{eq: mean field simplified} is satisfied with this $V$.

To see it, note that
\beq
S^\dag x_iS=\sqrt{3}x_i,
\quad
S^\dag p_iS=p_i/\sqrt{3},
\quad
C^\dag x_iC=x_i,
\quad
C^\dag p_iC=p_i+gY_i.
\eeq
Therefore,
\beq
\begin{split}
V^\dag (H_{\rm MF}/E_0)V=&\sum_i\left(b_{i\uparrow}^\dag b_{i\uparrow}-\frac{1}{2}\right)+\frac{1}{2\times 3}\sum_i\left(p_i^2+x_i^2\right)\\
=&\sum_i\left(b_{i\uparrow}^\dag b_{i\uparrow}+\frac{1}{3}b_{i\downarrow}^\dag b_{i\downarrow}\right)-\frac{N_s}{3},
\end{split}
\eeq
which is equivalent to Eq. \eqref{eq: mean field simplified}.

Because $H_0$ in Eq. \eqref{eq: atomic insulator} is gapped and has a unique ground state, which is the vacuum, $H_{\rm MF}$ is also gapped and has a unique ground state.

\subsection{Average boson number in the ground state}

Finally, we show that $\langle b_i^\dag b_i\rangle=1$ in the ground state of $H_{\rm MF}$ for all sites $i$.

The ground state of $H_{\rm MF}$ is $|\psi_{\rm MF}\rangle=V|0\rangle=CS|0\rangle$, where $|0\rangle$ is the vacuum state with no boson at any site. So
\beq
\begin{split}
    \langle\psi_{\rm MF}|b_i^\dag b_i|\psi_{\rm MF}\rangle=&\langle 0|V^\dag b_i^\dag b_iV|0\rangle=\langle 0|V^\dag b_{i\downarrow}^\dag b_{i\downarrow}V|0\rangle=\frac{1}{2}\langle 0|V^\dag (x_i^2+p_i^2)V|0\rangle-\frac{1}{2}\\
    =&\frac{1}{2}\langle 0|3x_i^2+\frac{p_i^2}{3}+3g^2Y_i^2|0\rangle-\frac{1}{2}=\frac{1}{2}\times\frac{1}{2}\times(3+\frac{1}{3}+9\times\frac{8}{27})-\frac{1}{2}=1.
\end{split}
\eeq

\section{``Decoupling" the lattice gauge theory} \label{app: decoupling}

In this section, we present a finite-depth quantum circuit that ``decouples" the Hamiltonian of the lattice gauge theory in the main text
\beq \label{eq: Hamiltonian of gauge theory supp}
\begin{split}
H_{\rm LGT}=&E_0\sum_ib_i^\dag b_i + i gE_0 \sum_{\langle i, j\rangle}(b_{i\downarrow}Z_{ij}b_{j\downarrow}-b_{i\downarrow}^\dag Z_{ij} b_{j\downarrow}^\dag)
+\frac{g^2E_0}{2}\sum_{\langle\langle i, j\rangle\rangle}
(b_{i\downarrow}+b_{i\downarrow}^\dag)Z_{ik}Z_{kj}(b_{j\downarrow}+b_{j\downarrow}^\dag)\\
&-K\sum_p\left(\prod_{\langle ij\rangle\in\partial p}Z_{ij}\right).
\end{split}
\eeq

In fact, this circuit is simply a modification of Eq. \eqref{eq: circuit 1}. To define it, we first define
\beq
\tilde S=e^{-\frac{i\ln 3}{4}\sum_i(x_ip_i+p_ix_i)},
\quad
\tilde C=e^{ig\sum_{\langle i,j\rangle}x_iZ_{ij}x_j},
\eeq
and then
\beq \label{eq: circuit 2}
U=\tilde C\tilde S.
\eeq
In the above, $\tilde S$ is the same as $S$ in Eq. \eqref{eq: gates 1}, and $\tilde C$ includes additional operators of gauge connections $Z_{ij}$ compared to $C$ in Eq. \eqref{eq: gates 1}. Now both $\tilde S$ and $\tilde C$ preserve the Gauss law, and $U$ defined Eq. \eqref{eq: circuit 2} preserves the Gauss law as well as the translation and $U(1)_A\times U(1)_B$ symmetries.

Using similar calculations as in Sec. \ref{app: mean field}, it is straightforward to check that
\beq
U^\dag H_{\rm LGT}U=\frac{E_0}{3}\sum_{i}(b_{i\downarrow}^\dag b_{i\downarrow}+3b_{i\uparrow}^\dag b_{i\uparrow})-K\sum_p\left(\prod_{\langle ij\rangle\in\partial p}Z_{ij}\right) - \frac{N_s E_0}{3}
\eeq

We note that the matter fields and gauge fields are still coupled via the Gauss law, although the Hamiltonian $U^\dag H_{\rm LGT}U$ takes a seemingly decoupled form. The ground state of the transformed Hamiltonian $U^\dag H_{\rm LGT}U$ can be written as
\beq \label{eq: stripe off the toric code}
|0\rangle\otimes |{\rm toric\ code}\rangle,
\eeq
where $|0\rangle$ represents the vacuum state for the matter fields, and $|{\rm toric\ code}\rangle$ can be viewed as a modified toric code model defined on the links of the honeycomb lattice, which satisfies
\beq
\prod_{\langle ij\rangle\in\partial p}Z_{ij}|{\rm toric\ code}\rangle=|{\rm toric\ code}\rangle,
\eeq
for all hexagonal plaquettes $p$ and
\beq
\prod_{j\sim i}X_{ij}|{\rm toric\ code}\rangle=-|{\rm toric\ code}\rangle
\eeq
for all sites $i$. From Eq. \eqref{eq: stripe off the toric code}, it is natural to attribute the $\mathbb{Z}_2$ topological order purely to the degrees of freedom on the links, but we should keep in mind that the degrees of freedom at the sites and the links are still coupled via the Gauss law.

\section{Schwinger bosons with a non-interacting mean field do not admit a Kitaev-type exact treatment} \label{app: always non-exact}

Our gauge connection in the main text is obtained by adding extra degrees of freedom on links, which is why this treatment predicts a microscopically forbidden quantum phase. On the other hand, the gauge theoretic treatment could in principle be exact, if the gauge connections can be introduced in a way where they are written purely in terms of the matter fields \cite{Kitaev2005, Yao2010, Ma2022}. One may wonder whether we can also introduce our gauge connections in a way so that they can also be written purely using the matter fields, just as the exact treatment in Refs. \cite{Kitaev2005, Yao2010, Ma2022}. If this is possible, then there may be another gauge theoretic treatment that does not introduce additional degrees of freedom and can potentially respect all microscopic constraints.

In this section, we show that such an exact treatment is impossible as long as the Schwinger bosons have a non-interacting mean field. We will first review Kitaev's exact treatment in Sec. \ref{subapp: Kitaev}, then explain the meaning of our statement in Sec. \ref{subapp: exact boson}, and present the proof in Sec. \ref{subapp: bosons are not exact}.

\subsection{Review of Kitaev's exact treatment} \label{subapp: Kitaev}

We begin with reviewing the exact treatment by Kitaev in Ref. \cite{Kitaev2005}, which is arguably the most celebrated example of this type.

The spin model in Ref. \cite{Kitaev2005} is also defined on a honeycomb lattice where each site hosts a spin-1/2 moments. Kitaev introduced 4 types of Majorana operators $\gamma^x_i$, $\gamma^y_i$, $\gamma^z_i$ and $c_i$ at site $i$, and wrote the spin operator
\beq
S_i^{x,y,z}=i\gamma_i^{x,y,z}c_i/2
\eeq
with a constraint
\beq
D_i=\gamma_i^x\gamma_i^y\gamma_i^zc_i=1.
\eeq
These four types of Majorana fermions will be identified as the matter fields in an emergent $\mathbb{Z}_2$ gauge theory, and $D_i$ generates the $\mathbb{Z}_2$ gauge transformation on $\gamma_i^{x,y,z}$ and $c_i$, \ie $D_i^2=1$, $D_i\gamma_j^{x,y,z}D_i=(-1)^{\delta_{ij}}\gamma_j^{x,y,z}$ and $D_ic_jD_i=(-1)^{\delta_{ij}}c_j$.

Since the honeycomb lattice is a trivalent lattice, all bonds were classified into three types, $x$, $y$ and $z$, so that one can define an operator on an $\alpha$-type link (with $\alpha\in\{x, y, z\}$) as
\beq
\hat u_{ij}^\alpha=i\gamma_i^\alpha\gamma_j^\alpha,
\eeq
where $i$ and $j$ are the two sites connected by this link. Note that given the two sites $i$ and $j$, the type of the bond $\alpha$ is already fixed and there is in principle no need to introduce the superscript $\alpha$ in $\hat u^\alpha_{ij}$. Here it is introduced to match the notation in the right hand side of this equation, which also contains $\alpha$.

Importantly, we note that this operator $\hat u_{ij}^\alpha$ is written purely using the matter fields, and it satisfies
\beq \label{eq: Kitaev link algebra}
\hat u_{ij}^{\alpha\dag}=\hat u_{ij}^\alpha,
\quad
\hat u_{ij}^{\alpha 2}=1,
\quad
[\hat u_{ij}^\alpha, \hat u_{kl}^\beta]=0,
\quad
D_i\hat u_{jk}^\alpha D_i=(-1)^{\delta_{ij}+\delta_{ik}}\hat u_{jk}^\alpha.
\eeq
These relations are precisely what the gauge connections of an emergent $\mathbb{Z}_2$ gauge field should satisfy, if $D_i$ is interpreted as the generator of the gauge transformation on matter fields. Therefore, we can proceed by identifying the operators $\hat u_{ij}^\alpha$ as the $\mathbb{Z}_2$ gauge connections, which allows us to map the original system to a $\mathbb{Z}_2$ gauge theory coupled to fermionic matter. Moreover, the ground state of Kitaev's mean-field Hamiltonian is an eigenstate of all $\hat u^\alpha_{ij}$, which makes the model exactly solvable.

\subsection{Schwinger bosons with a non-interacting mean field and Kitaev-type exact treatment} \label{subapp: exact boson}

In the following, we will show that a similar treatment as in Ref. \cite{Kitaev2005} is impossible for any Schwinger boson construction as long as the Schwinger bosons have a non-interacting mean field. In this subsection, we first clarify what we mean by a Schwinger boson construction with a non-interacting mean field and a Kitaev-type exact treatment, and we prove its impossibility in the next subsection.

First, we demand that the Hamiltonian of the system can be written as a $\mathbb{Z}_2$ lattice gauge theory, where each term in the Hamiltonian is gauge invariant and contains either zero or two creation and/or annihilation operators of the bosons. Concretely, each term can be a gauge invariant product of the gauge connections, electric fields and zero or two operators of the Schwinger bosons. The Hamiltonian $H_{\rm LGT}$ in the main text belongs to this type. The reason we say that these bosons have a non-interacting mean field is because deep in the deconfined phase, under a specific gauge with all gauge connections $Z_{ij}$ fixed, the Hamiltonian becomes a quadratic mean-field Hamiltonian of the bosons. Note that Kitaev's model in Ref. \cite{Kitaev2005} is a natural fermionic version of such systems.

In the present context, we always assume that the gauge theory is deep in the deconfined phase and we can fix the $\mathbb{Z}_2$ gauge connections to get the quadratic mean-field Hamiltonian. With slight abuse of notation, we also denote this general quadratic mean-field Hamiltonian by $H_{\rm MF}$, which does not have to be the same as the one in the main text. We assume that $H_{\rm MF}$ has orthonormal ground states $|\psi_{\rm MF}^a\rangle$, where $a=1, 2, \cdots, D$ with $D$ the ground state degeneracy, which can potentially be infinite. We further demand that
\beq \label{eq: boson number constraint}
\langle\psi_{\rm MF}^a| b_i^\dag b_i|\psi_{\rm MF}^a\rangle=1
\eeq
for all sites $i$ and all $a$. 

By having a Kitaev-type exact treatment, we mean that some operators $\hat u_{ij}$ that are purely written in terms of the Schwinger bosons exist and satisfy the analogs of Eq. \eqref{eq: Kitaev link algebra}, which now reads
\begin{equation}\label{eq:link-algebra}
    \hat u_{ij}^\dagger=\hat u_{ij},\qquad
    \hat u_{ij}^2=1,\qquad
    [\hat u_{ij},\hat u_{kl}]=0,\qquad
    P_i\hat u_{jk}P_i
    =(-1)^{\delta_{ij}+\delta_{ik}}\hat u_{jk},
\end{equation}
where $P_i=(-1)^{b_i^\dag b_i}$ generates the $\mathbb{Z}_2$ gauge transformations on $b_i$, \ie $P_i^2=1$ and $P_ib_jP_i=(-1)^{\delta_{ij}}b_j$. Moreover,
\beq \label{eq: fixed gauge state}
\hat u_{ij}|\psi_{\rm MF}^a\rangle=u_{ij}^a|\psi_{\rm MF}^a\rangle,
\eeq
where $u_{ij}^a=\pm 1$ for all $a=1, 2, \cdots, D$.

If all above conditions can be satisfied, we say that the system allows a Kitaev-type exact treatment, where the Schwinger bosons have a non-interacting mean field. Note that replacing all bosons by fermions in the above conditions, these conditions are satisfied by Kitaev's treatment in Ref. \cite{Kitaev2005}. Also, for our own mean-field Hamiltonian $H_{\rm MF}$ of the Schwinger bosons, its ground state satisfies Eq. \eqref{eq: boson number constraint}.

However, below we show that the above conditions cannot all be simultaneously satisfied, so Schwinger bosons with a non-interacting mean field do not admit a Kitaev-type exact treatment, in the sense specified above.

\subsection{Schwinger bosons with a non-interacting mean field do not admit a Kitaev-type exact treatment} \label{subapp: bosons are not exact}

The key of the above claimed impossibility includes the following ingredients:
\begin{enumerate}
    \item Eq. \eqref{eq: boson number constraint} and the fact that $H_{\rm MF}$ is quadratic implies that the ground state of $H_{\rm MF}$ is unique, and this state is a Gaussian state with $\langle b_i\rangle=0$ at all sites $i$. We denote this unique ground state by $|\psi_{\rm MF}\rangle$.

    \item Eqs. \eqref{eq:link-algebra} and \eqref{eq: fixed gauge state} force $\langle\psi_{\rm MF}|P_i|\psi_{\rm MF}\rangle=0$ for all $i$, but a Gaussian state $|\psi_{\rm MF}\rangle$ with $\langle\psi_{\rm MF}| b_i|\psi_{\rm MF}\rangle=0$ always has $\langle\psi_{\rm MF}|P_i|\psi_{\rm MF}\rangle>0$, which then leads to a contradiction.
\end{enumerate}

In the following, we explain both points.

To understand the uniqueness of the ground state, we note that any quadratic Hamiltonians of $N$ modes of bosons that is bounded from below can be written in a canonical form after a Bogoliubov-type transformation:
\beq
H_{\rm canonical}=\sum_{k=1}^N(u_k X_k^2+v_kP_k^2),
\eeq
where $k$ labels the modes, $u_k$ and $v_k$ are non-negative, and $[X_{k_1}, P_{k_2}]=i\delta_{k_1k_2}$, $[X_{k_1}, X_{k_2}]=0$ and $[P_{k_1}, P_{k_2}]=0$ \cite{COLPA1978327, COLPA1986377, Xu2020, Liu2026}. In principle, the right hand side of the above equation can also contain a constant operator, which is suppressed because it is unimportant. In our case, $N=2N_s$, where the factor of 2 is due to the two spins.

Depending on whether $u_k$ and $v_k$ are zero or strictly positive, the spectrum of $H_{\rm canonical}$ takes different forms. It is clear that if for $u_k=0$ but $v_k>0$ or $u_k>0$ but $v_k=0$ any $k$, the ground state of $H_{\rm canonical}$ cannot be normalized, so the assumption of the existence of orthonormal ground states of $H_{\rm MF}$ implies that for any $k$ either $u_k>0$ and $v_k>0$ or $u_k=v_k=0$. Therefore, the ground state degeneracy is either 1 or infinity. More precisely, if $u_k>0$ and $v_k>0$ for all $k$, then there is a unique ground state. As long as $u_k=v_k=0$ for any $k$, the ground state degeneracy will be infinite.

Now we use Eq. \eqref{eq: boson number constraint} to show that the ground state degeneracy is finite, which, combined with the above argument, implies that the ground state is unique. To see the finiteness of the ground state degeneracy, first note that Eq. \eqref{eq: boson number constraint} means that for each $a$
\beq
\langle\psi_{\rm MF}^a|\sum_ib_i^\dag b_i|\psi_{\rm MF}^a\rangle=N_s.
\eeq
Denote the projector into the subspace with $n$ bosons in the entire system by $\Pi_n$. Then the above equation can be written as
\beq
\sum_{n=0}^\infty np_n^{(a)}=N_s,
\eeq
where $p_n^{(a)}=\langle\psi_{\rm MF}^a|\Pi_n|\psi_{\rm MF}^{a}\rangle$ is the probability to find $n$ bosons in the entire system in the state $|\psi_{\rm MF}^{(a)}\rangle$. The Markov inequality then yields
\beq
\sum_{n\geqslant 2N_s}p_n^{(a)}\leqslant \frac{N_s}{2N_s}=\frac{1}{2},
\eeq
so
\beq
\sum_{n<2N_s}\langle\psi_{\rm MF}^a|\Pi_n|\psi_{\rm MF}^{a}\rangle=\sum_{n<2N_s}p_n^{(a)}=1-\sum_{n\geqslant 2N_s}p_n^{(a)}\geqslant\frac{1}{2}.
\eeq
Summing over the orthonormal ground states over $a=1,2, \cdots, D$ in the left and right hand sides of the above inequality yields
\beq
\sum_{a=1}^D\sum_{n<2N_s}\langle\psi_{\rm MF}^a|\Pi_n|\psi_{\rm MF}^{a}\rangle\geqslant\frac{D}{2}.
\eeq
Noting that
\beq
\sum_{a=1}^D\sum_{n<2N_s}\langle\psi_{\rm MF}^a|\Pi_n|\psi_{\rm MF}^{a}\rangle\leqslant{\rm Tr}(\sum_{n<2N_s}\Pi_n),
\eeq
which is finite for any finite $N_s$, we see that $D$ is finite for any finite $N_s$. Combined with the previous discussion, $D=1$, \ie there is a unique ground state.

Because $H_{\rm MF}$ has a unique ground state and the $\mathbb{Z}_2$ symmetry, the ground state $|\psi_{\rm MF}\rangle$ is a $\mathbb{Z}_2$ symmetric Gaussian state where $\langle\psi_{\rm MF}|b_i|\psi_{\rm MF}\rangle=0$ for all $i$. This completes the argument for the first ingredient mentioned at the beginning of this subsection.

Next, we turn to the second ingredient.

To see that Eqs. \eqref{eq:link-algebra} and \eqref{eq: fixed gauge state} force $\langle\psi_{\rm MF}|P_i|\psi_{\rm MF}\rangle=0$, note that
\beq
\langle\psi_{\rm MF}|P_i|\psi_{\rm MF}\rangle=\langle\psi_{\rm MF}|u_{ij}P_iu_{ij}|\psi_{\rm MF}\rangle=\langle\psi_{\rm MF}|\hat u_{ij}P_i\hat u_{ij}|\psi_{\rm MF}\rangle=-\langle\psi_{\rm MF}|P_i|\psi_{\rm MF}\rangle,
\eeq
so $\langle\psi_{\rm MF}|P_i|\psi_{\rm MF}\rangle=0$. Here we have used $u_{ij}=\pm 1$ in the first equation, Eq. \eqref{eq: fixed gauge state} in the second equation and Eq. \eqref{eq:link-algebra} in the third equation.

For a Gaussian state $|\psi_{\rm MF}\rangle$ with $\langle\psi_{\rm MF}|b_i|\psi_{\rm MF}\rangle=0$ for all $i$, the reduced density matrix $\rho_i$ at any single site $i$ is also a Gaussian state satisfying ${\rm Tr}(\rho_i b_i)=0$ \cite{Adesso2014}. The expectation value of the parity operator $P_i$ on such a state has been calculated before \cite{Griffet2022}, which yields
\beq
{\rm Tr}(\rho_iP_i)={\rm Tr}(\rho_i^2),
\eeq
which is always positive. So $\langle\psi_{\rm MF}|P_i|\psi_{\rm MF}\rangle>0$. This result contradicts the previous result that says $\langle\psi_{\rm MF}|P_i|\psi_{\rm MF}\rangle=0$, and the above argument implies that a Schwinger boson construction with a non-interacting mean field cannot admit a Kitaev-type exact treatment in the sense discussed in Sec. \ref{subapp: exact boson}.

In passing, we note that a straightforward calculation leads to ${\rm Tr}(\rho_i^2)=1/3$ for the state $|\psi_{\rm MF}\rangle$ discussed in Sec. \ref{app: mean field}, which is indeed positive.

\bibliography{lib.bib}